\documentclass[twocolumn,aps,prd,groupedaddress,floatfix,longbibliography]{revtex4-2}
\usepackage{amssymb,amsmath}
\usepackage{graphicx}
\usepackage{epsfig}
\usepackage{epstopdf}
\usepackage{enumitem}
\usepackage{xcolor}
\xdefinecolor{mylinkcolor}{rgb}{0,0,0.5}
\usepackage[bookmarksnumbered, bookmarksopen, bookmarksopenlevel=2,breaklinks=true,colorlinks=true, filecolor=mylinkcolor,citecolor=mylinkcolor,linkcolor=mylinkcolor,urlcolor=mylinkcolor,menucolor=mylinkcolor]{hyperref}
\usepackage{CJK}

\begin{document}
\begin{CJK*}{UTF8}{gbsn}
\title{Cosmic variance of the stochastic gravitational-wave background with alternative polarizations in pulsar timing arrays}

\author{Yu Hu (胡宇)}
\email{yuhu@yangtzeu.edu.cn}

\author{Ji-Ming Yu (俞继铭)}
\email{jimingyu@yangtzeu.edu.cn}

\author{Cheng-Gang Shao (邵成刚)}
\email{Contact author: cgshao@hust.edu.cn}
\affiliation{School of Physics and Optoelectronic Engineering, Yangtze University, Jingzhou 434023, People's Republic of China}

\begin{abstract}
    Pulsar timing arrays (PTAs) detect the stochastic gravitational-wave background (SGWB) by measuring the spatial cross-correlation of timing residuals between pulsar pairs.
    The large number of pulsar pairs available provides an opportunity to test theories of gravity,
    because different theories of gravity predict distinguishable inter-pulsar spatial correlation patterns corresponding to different polarizations of gravitational waves,
    with the general-relativistic prediction known as the Hellings--Downs curve.
    However, the randomness of the SGWB causes the measured cross-correlation signal to deviate from the theoretical spatial correlation curve.
    Averaging over many pairs of pulsars can reduce the deviation, but there is a lower limit called the cosmic variance.
    In this paper, we investigate how the spatial correlation curves corresponding to different polarizations are affected by the variance of the SGWB.
    We first present the formula for calculating the variance of the averaged statistic for any number of pulsars pairs,
    and then analyze the limit as the number approaches infinity, which is the cosmic variance.
    Furthermore, when different polarization components exist in a mixture, the variance of the measured correlation signal is not simply the sum of the variances of each component,
    but also depends on the covariance between different polarization components.
    The cosmic covariance between different polarizations is obtained in a similar manner. 
    Our results can be used to estimate the uncertainty of the correlation signal in alternative-polarization analyses of the SGWB with PTAs.
\end{abstract}

\maketitle
\end{CJK*}

\section{Introduction\label{sec1}}

Pulsar timing arrays (PTAs) provide a galactic-scale detector for gravitational waves (GWs) in the nanohertz frequency band.
By monitoring the times of arrival of radio pulses from a set of millisecond pulsars over baselines of a decade or more,
PTAs search for the correlated timing residuals induced by GWs propagating through the Galaxy \cite{1978SvA_PTA,1979ApJ_PTA_GW,1990ApJ_PTA}.
For an isotropic and unpolarized stochastic gravitational-wave background (SGWB) in general relativity (GR),
the cross-correlation statistic constructed from the timing residuals of two pulsars
depends only on the angular separation $\gamma$ between their lines of sight
and follows the Hellings--Downs (HD) curve \cite{1983apj_HD_curve}.
This distinctive angular pattern is the primary observational signature of the SGWB.
Four worldwide collaborations have reported evidence for a nanohertz SGWB in their respective latest releases,
with inter-pulsar correlations consistent with the HD curve,
including NANOGrav \cite{2023ApJL_NG15_GWB}, EPTA \cite{2023aa_EPTA_GWB},
PPTA \cite{2023ApJL_PPTA_GWB}, and CPTA \cite{2023raa_CPTA_GWB}.

The inter-pulsar spatial correlation also encodes the polarization content of the SGWB.
In general metric theories of gravity, GWs may contain up to two tensor, two vector, and two scalar polarization modes,
whereas GR allows only the two tensor polarizations \cite{1973prd_test_polarization_GW}.
Each polarization produces a distinct overlap reduction function (ORF),
so that the measured spatial correlation pattern can be used to decompose the SGWB into its polarization components
and to test gravity in the nanohertz regime \cite{2008ApJ_Lee_ORF_nonGR,2012prd_ORF_nonGR,2015prd_PTA_GWB_nonGR,
2022prd_ORF_PTA_series_nonGR,2022prd_PTA_ORF,2025prd_ORF_universal}.
Searches for the SGWB with alternative polarizations have been performed on different PTA data sets
\cite{2018prl_constrain_nonGR_PTA_GWB, 2021ApJL_nonGR_GWB_NG12, 2021SCPMA_nonGR_GWB_NG12, 2022apj_constrain_nonGR_PTA_GWB,
2024A&A_Bernardo_Ng,2024PRD_nonGR_SGWB_NG15, 2024ApJL_ST_SGWB_NG15,2025prd_optstat_Hu}.

Even without considering the effects of alternative polarizations, the randomness of the SGWB can still produce deviations from the HD curve, which may limit the measurement accuracy.
The correlation measured for a given pulsar pair is a single realization of a stochastic process,
and even for a Gaussian, isotropic, and unpolarized background it fluctuates around the spatial correlation curve with a large variance.
Averaging over many pairs with the same angular separation suppresses the variance of the correlation statistic, 
but the variance cannot be reduced to zero even in the limit of an infinite number of pulsar pairs.
The lower limit of the variance is called the cosmic variance, which arises because all pulsar pairs sample the same GW field and their correlations are therefore statistically dependent
\cite{2023PRD_HD_var,2023PRD_HD_var_2}.
Allen derived the cosmic variance of the HD correlation \cite{2023PRD_HD_var},
and Allen and Romano extended the calculation to an arbitrary set of pulsars \cite{2023PRD_HD_var_2}
and developed an optimal reconstruction of the HD correlation \cite{2025PRL_HD_var}.
Power-spectrum and harmonic-space formulations provide complementary ways to compute these uncertainties
\cite{2014PRD_PTA_spherical_GWB,2015prd_PTA_GWB_nonGR,2017ApJ_Harmonic_PTA_var,2022JCAP_PTA_GWB_var,2023JCAP_PTA_GWB_var,2024PRD_PTA_GWB_var,2024PRD_Agarwal_Romano}.
The cosmic variance therefore sets a fundamental floor on the precision with which the spatial correlation pattern,
and hence the polarization content of the SGWB, can be determined.

The analysis of alternative polarizations also needs to account for the impact of cosmic variance, and related studies are less complete.
Harmonic-space analyses have extended the ORF formalism to arbitrary polarizations \cite{2015prd_PTA_GWB_nonGR},
and a power-spectrum formalism has been used to compute the cosmic variance of tensor, vector,
and scalar polarizations for a range of propagation speeds \cite{2022JCAP_PTA_GWB_var}.
However, closed-form analytic expressions for the cosmic variance of vector and breathing modes,
comparable to the analytic HD cosmic variance in \cite{2023PRD_HD_var}, are still lacking.
Moreover, previous treatments have mostly considered one polarization at a time.
If the SGWB contains a mixture of polarizations, the variance of the measured correlation is not the sum of the variances
of the individual components: cross terms proportional to the cosmic covariance between different polarizations also contribute,
and these have not been derived.
This paper addresses these issues.

We derive analytic expressions for the cosmic variance of the tensor, vector, and breathing polarizations
and for the cosmic covariance between them.
The paper is organized as follows.
Sec.~\ref{sec2} introduces the cross-correlation analysis; Secs.~\ref{sec3} and~\ref{sec4} derive the mean and variance
of the correlation statistic for a single pulsar pair and for a binned average over multiple pairs;
Sec.~\ref{sec5} presents the cosmic variance and covariance for different polarizations;
Sec.~\ref{sec6} examines the implications for polarization resolution; and Sec.~\ref{sec7} concludes.

\section{Cross-Correlation Analysis for Pulsar Timing Arrays\label{sec2}}
An astronomical SGWB is composed of the incoherent superposition of gravitational waves originating from different directions.
For an individual source of GW, the metric perturbation in transverse-traceless gauge can be written as \cite{2017lrr_detection_GWB}
\begin{equation}
    h_{i j}(t, \vec{x})=\int d^2\hat{n}\int d f \sum_{A} h_{A}(f, \hat{n}) e_{i j}^{A}(\hat{n}) e^{i 2 \pi f(t+\hat{n} \cdot \vec{x} / c)},
\end{equation}
where $A$ denotes the polarization mode, $e_{i j}^{A}(\hat{n})$ is the polarization tensor,
and $\hat{n}$ is the propagation direction of the wave.
In general relativity, there are only two tensor polarization modes, namely plus ($+$) and cross ($\times$) modes:
\begin{equation}
    \begin{aligned}
    &e^{+}_{ij}(\hat{n})=\hat{\theta}_i \hat{\theta}_j - \hat{\phi}_i \hat{\phi}_j , 
    & &e^{\times}_{ij}(\hat{n})=\hat{\theta}_i \hat{\phi}_j + \hat{\phi}_i \hat{\theta}_j.
    \end{aligned}
\end{equation}
The unit vectors $\hat{n}$, $\hat{\theta}$, and $\hat{\phi}$ form a right-handed orthonormal basis,
with $\hat{\theta}$ and $\hat{\phi}$ spanning the plane perpendicular to the propagation direction $\hat{n}$;
the source lies in the direction $-\hat{n}$.
Their representations in Cartesian coordinates are given by 
\begin{equation}
    \begin{aligned}
        &\hat{n}=(\sin \theta \cos \phi, \sin \theta \sin \phi, \cos \theta), \\
        &\hat{\theta}=(\cos \theta \cos \phi, \cos \theta \sin \phi,-\sin \theta), \\
        &\hat{\phi}=(-\sin \phi, \cos \phi, 0).
    \end{aligned}
\end{equation}
In alternative theories of gravity, there may exist up to four additional polarization modes,
namely two vector modes ($x$ and $y$) and two scalar modes (breathing $b$ and longitudinal $l$)
\cite{2025llr_GR_GW}:
\begin{equation}
    \begin{aligned}
        &e^{x}_{ij}(\hat{n})=\hat{\theta}_i \hat{n}_j + \hat{n}_i \hat{\theta}_j ,
        & &e^{y}_{ij}(\hat{n})=\hat{\phi}_i \hat{n}_j + \hat{n}_i \hat{\phi}_j , \\
        &e^{b}_{ij}(\hat{n})=\hat{\theta}_i \hat{\theta}_j + \hat{\phi}_i \hat{\phi}_j,
        & &e^{l}_{ij}(\hat{n})=\sqrt{2}\hat{n}_i \hat{n}_j .
    \end{aligned}
\end{equation}

We consider an isotropic, stationary, and unpolarized Gaussian SGWB in this work, which satisfies
\begin{equation}
    \langle h_{A}(f, \hat{n}) h_{A'}^{*}(f', \hat{n}') \rangle = \frac{1}{8 \pi} S_{h}^{A}(f) \delta_{A A'} \delta(f-f') \delta^{2}(\hat{n}, \hat{n}').
\end{equation}
Here $S_h^{A}(f)$ is the one-sided power spectral density (PSD) of the SGWB for polarization mode $A$.
The unpolarized condition implies $S_h^{+}(f)=S_h^{\times}(f)=S_h^T(f)/2$ and $S_h^{x}(f)=S_h^{y}(f)=S_h^V(f)/2$.

PTAs detect GWs by measuring the time of arrival (TOA) of radio pulses from a network of millisecond pulsars.
The timing residual induced by an SGWB for a pulsar located in the direction $\hat{p}$ is given by
\begin{equation}
    r(t)=\sum_{A} \int_{-\infty}^{\infty} d f \frac{1}{i 2 \pi f}\int d \hat{n} R^{A}(f,\hat{n}) h_{A}(f, \hat{n}) e^{i 2 \pi f t},
\end{equation}
where $R^{A}(f,\hat{n})$ is the response function of the pulsar to the GW propagating along $\hat{n}$ with polarization $A$:
\begin{equation}
    R^{A}(f,\hat{n})=\frac{1}{2} \frac{\hat{p}^{i} \hat{p}^{j} e_{i j}^{A}(\hat{n})}{1+\hat{n} \cdot \hat{p}} \left[1-e^{-\frac{i 2 \pi f L }{c}(1+\hat{n} \cdot \hat{p})}\right].
\end{equation}
The two terms in the square brackets represent the Earth term and the pulsar term, respectively \cite{2017lrr_detection_GWB}.
The corresponding frequency-domain representation of the timing residual is
\begin{equation}
    \tilde{r}(f)=\frac{1}{i 2 \pi f} \sum_{A} \int d \hat{n} R^{A}(f,\hat{n}) h_{A}(f, \hat{n}).
\end{equation}

Detection of an SGWB with a PTA relies on cross-correlation analysis of timing residuals from different pulsars.
Because of the irregular sampling, transforming the data to the frequency domain can introduce additional complications and biases.
Therefore, cross-correlation analysis is more commonly performed in the time domain directly.
The cross-correlation between timing residuals from two pulsars labeled $a$ and $b$ is given by
\begin{equation}
    S_{ab}(t,t') =  r_a(t) r_b(t').
\end{equation}
Although time-domain statistics are often used in practical data analysis,
the frequency-domain statistic is more convenient for theoretical calculations and is given by
\begin{equation}
    \tilde{S}_{ab}(f) = \tilde{r}_a(f) \tilde{r}_b^*(f).
\end{equation}

\section{Mean and Variance of the Correlation Statistic for a Pair of Pulsars\label{sec3}}
The mean of the frequency-domain cross-correlation statistic \cite{1999prd_SGWB_detecte} is
\begin{equation}
    \begin{aligned}
    \tilde{\mu}_{ab}(f) &= \langle \tilde{S}_{ab}(f) \rangle 
    =  \sum_{A,A'} \int d \hat{n} \int d \hat{n}' \frac{1}{4 \pi^2 f^2}\\
    &
    \times R_a^{A}(f,\hat{n}) R_b^{A'*}(f,\hat{n}') \langle h_{A}(f, \hat{n}) h_{A'}^*(f, \hat{n}') \rangle\\
    &= \frac{1}{4 \pi^2 f^2} \frac{1}{8 \pi}\sum_{A} S_{h}^{A}(f) \int d \hat{n} R_a^{A}(f,\hat{n}) R_b^{A*}(f,\hat{n})  \\
    &= \frac{1}{8 \pi^2 f^2} \sum_{A} S_{h}^{A}(f)\Gamma_{ab}^{A}(f)\\
    &= \sum_{A} \tilde{\rho}^A_{ab}(f),
    \end{aligned}
\end{equation}
where we define the contribution of each component as $\tilde{\rho}^A_{ab}(f) \equiv \tilde{H}^A(f) \Gamma_{ab}^{A}(f)$ with $\tilde{H}^A(f) = \frac{S_{h}^{A}(f)}{8 \pi^2 f^2}$.
The ORFs for different polarization modes are defined as
\begin{equation}\label{eq:orf_general}
    \Gamma_{ab}^{A}(f) = \frac{1}{4 \pi \Lambda^A} \int d \hat{n} \sum_{P \in A} R_a^{P}(f,\hat{n}) R_b^{P*}(f,\hat{n}),
\end{equation}
where $\Lambda^A$ is the number of polarization states for mode $A$: $\Lambda^T=2$, $\Lambda^V=2$, and $\Lambda^B=\Lambda^L=1$.
The ORFs depend on the angular separation between the two pulsars and on the products of their distances and the GW frequency through the pulsar term \cite{2022prd_PTA_ORF}.
However, in the PTA sensitive frequency band and typical pulsar distances, the product of pulsar distance and GW frequency is very large ($fL/c \gg 1$).
Therefore, we can use the short-wavelength approximation, which neglects the pulsar term in the response function.
In this case, the ORFs (except for the longitudinal mode) become frequency-independent and depend only on the angular separation between the two pulsars, denoted by $\gamma_{ab}$.
The variance of the frequency-domain cross-correlation statistic is
\begin{equation}
    \begin{aligned}
    \tilde{\sigma}^2_{ab}(f) &= \langle |\tilde{S}_{ab}(f) - \tilde{\mu}_{ab}(f) |^2 \rangle \\
    &= \langle \tilde{r}_a(f) \tilde{r}_b^*(f) \tilde{r}_a^*(f) \tilde{r}_b(f) \rangle - |\tilde{\mu}_{ab}(f)|^2 \\
    &= \tilde{\mu}_{aa}(f) \tilde{\mu}_{bb}(f).
    \end{aligned}
\end{equation}
In a similar manner, the covariance between two pairs of pulsars, $ab$ and $cd$, is given by
\begin{equation}
    \begin{aligned}
    \tilde{C}_{ab,cd}&(f,f') = \langle (\tilde{S}_{ab}(f) - \tilde{\mu}_{ab}(f)) (\tilde{S}_{cd}^*(f') - \tilde{\mu}_{cd}^*(f')) \rangle \\
    &= \langle \tilde{r}_a(f) \tilde{r}_b^*(f) \tilde{r}_c^*(f') \tilde{r}_d(f') \rangle - \tilde{\mu}_{ab}(f) \tilde{\mu}_{cd}^*(f') \\
    &= \delta(f-f') \tilde{\mu}_{ac}(f) \tilde{\mu}_{bd}^*(f) + \delta(f+f') \tilde{\mu}_{ad}(f) \tilde{\mu}_{bc}^*(f).
    \end{aligned}
\end{equation}
These expressions follow from the Gaussianity of the SGWB, which allows the four-point function of the timing residuals to be reduced to products of two-point functions.

For the time-domain cross-correlation statistic, the mean is
\begin{equation}
    \begin{aligned}
    \mu_{ab}(\tau) &= \langle S_{ab}(t,t') \rangle 
    =  \sum_{A,A'} \int_{-\infty}^{\infty} d f \int_{-\infty}^{\infty} d f' \int d \hat{n} \int d \hat{n}' \\
    &\times\frac{e^{i 2 \pi (f t - f' t')}}{4 \pi^2 f f'} R_a^{A}(f,\hat{n}) R_b^{A'*}(f',\hat{n}') \langle h_{A}(f, \hat{n}) h_{A'}^*(f', \hat{n}') \rangle\\
    &= \sum_{A} \int_{-\infty}^{\infty} d f \frac{S_{h}^{A}(f)}{8 \pi^2 f^2} e^{i 2 \pi f (t - t')} \Gamma_{ab}^{A}(f)\\
    &= \sum_{A} \rho_{ab}^{A}(\tau).
    \end{aligned}
\end{equation}
where we have defined the mean statistic for time lag $\tau = t - t'$ for each polarization mode as
\begin{equation}
    \rho_{ab}^{A}(\tau)  = \int_{-\infty}^{\infty} d f \tilde{H}^A(f)  \Gamma_{ab}^{A}(f) e^{i 2 \pi f \tau}.
\end{equation}
Here $\rho_{ab}^{A}(\tau)$ is the inverse Fourier transform of $\tilde{\rho}_{ab}^{A}(f)$.
The ORFs for tensor, vector, and breathing modes are frequency-independent under the short-wavelength approximation, while the ORF for the longitudinal mode retains its frequency dependence.
Therefore, the mean correlation of timing residuals from two pulsars generally depends only on their angular separation except for the longitudinal mode:
\begin{equation}
    \rho_{ab}^A(\tau) = \Gamma^A(\gamma_{ab})H^A(\tau) \quad A \in \{T,V,B\},
\end{equation}
where $H^A(\tau) = \int_{-\infty}^{\infty} d f \tilde{H}^A(f) e^{i 2 \pi f \tau}$ and
$ \Gamma^A(\gamma_{ab}) = \lim\limits_{L_{a,b} \to \infty} \Gamma_{ab}^A(f)$ is the ORF in the short-wavelength approximation, which only depends on the angular separation $\gamma_{ab}$ between the two pulsars.
Specifically, the short-wavelength expressions for the ORFs of different polarization modes are given by
\cite{1983apj_HD_curve,2008ApJ_Lee_ORF_nonGR}
\begin{equation}
    \begin{aligned}
    &\Gamma^T(\gamma) = \frac{1}{3}\left[\frac{3}{8} + \frac{\cos \gamma}{8}
    +\frac{3(1-\cos \gamma)}{4} \ln \frac{1-\cos \gamma}{2}\right],\\
    &\Gamma^V(\gamma) = -\frac{1}{2} - \frac{2\cos\gamma}{3} - \frac{1}{2}\ln \frac{1-\cos \gamma}{2},\\
    &\Gamma^B(\gamma) = \frac{2}{3}\left[\frac{3}{8} + \frac{\cos\gamma}{8}\right].
    \end{aligned}
\end{equation}

\begin{figure}
    \centering
    \includegraphics[width=0.45\textwidth]{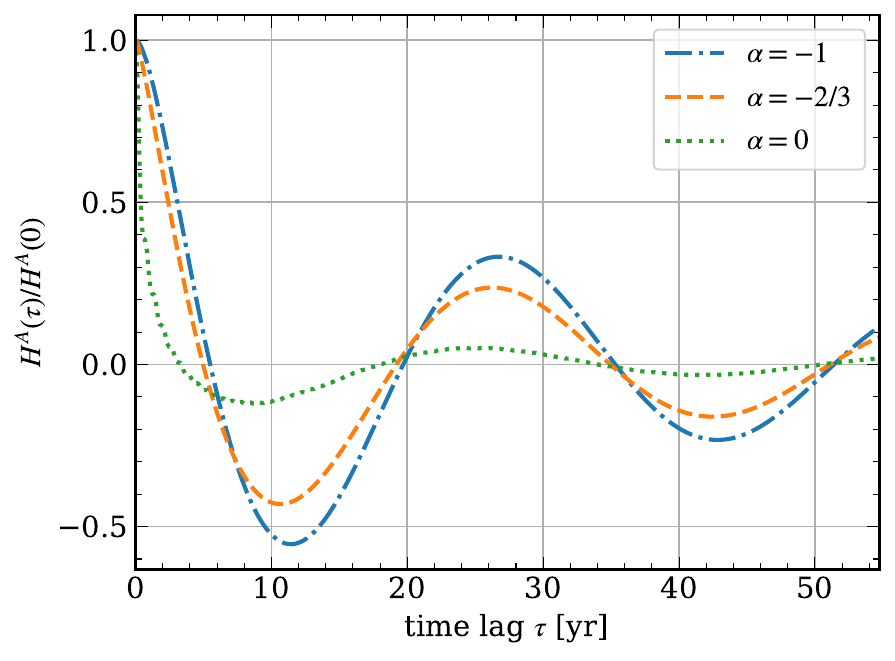}
    \caption{
    The mean of the cross-correlation statistic, normalized by its value at zero time lag, as a function of the time lag $\tau$
    for a power-law SGWB spectrum with different spectral indices. The SGWB frequency range is $10^{-9}$--$10^{-7}$ Hz.
    }
    \label{fig:Ca_time_lag}
\end{figure}

The relationship between the mean of the cross-correlation statistic and the time lag $\tau$ is determined by the shape of the SGWB spectrum $S_h^A(f)$, which is encoded in $H^A(\tau)$.
For the longitudinal mode, the frequency-dependent ORF modifies the relationship between the mean of the cross-correlation statistic and the time lag $\tau$ compared with the case of a frequency-independent ORF.
Overall, the cross-correlation as a function of time lag $\tau$ is determined by the shape of the SGWB spectrum, which implies that the SGWB sources can be inferred by analyzing the relationship between the mean of the cross-correlation statistic and the time lag $\tau$.
For a power-law SGWB spectrum, different spectral indices lead to different relationships between the cross-correlation statistic and the time lag $\tau$.
Fig.~\ref{fig:Ca_time_lag} shows the relationship between the normalized $H^A(\tau)$ and the time lag $\tau$ for a power-law SGWB spectrum with different indices.
The frequency range of the SGWB is set to $[10^{-9}, 10^{-7}]$ Hz, which is the typical frequency range for PTA detection.
As the time lag increases, the correlation weakens.
The rate of decrease is influenced by the spectral index of the SGWB, with a larger index exhibiting a more rapid decline as the time lag increases.
High-frequency SGWB components correspond to short time scales and the corresponding correlation therefore decreases more rapidly.

\begin{figure}
    \centering
    \includegraphics[width=0.45\textwidth]{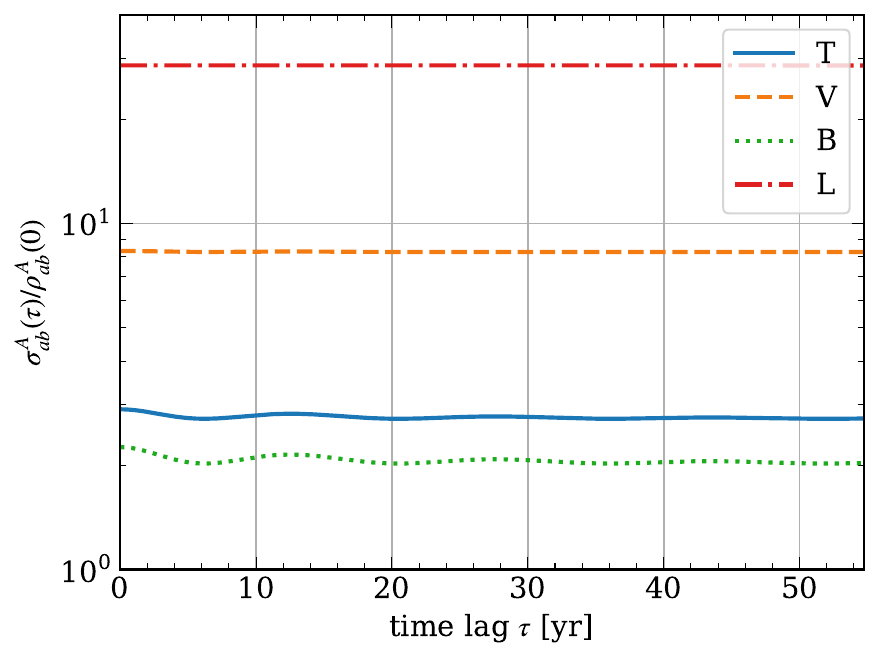}
    \caption{
    The variance of the cross-correlation statistic for different polarization modes as a function of the time lag $\tau$.
    The distances to the two pulsars are set to 1 kpc and 4 kpc, respectively, and the angular separation between the two pulsars is set to $0.3$.
    }
    \label{fig:variance_time_lag}
\end{figure}

The variance of the time-domain cross-correlation statistic is
\begin{equation}
    \begin{aligned}
    \sigma^2_{ab}(\tau) &= \langle |S_{ab}(t,t') - \mu_{ab}(\tau) |^2 \rangle \\
    &= \langle r_a(t) r_b(t') r_a(t) r_b(t') \rangle - |\mu_{ab}(\tau)|^2 \\
    &= \mu_{aa}(0) \mu_{bb}(0) + |\mu_{ab}(\tau)|^2.
    \end{aligned}
\end{equation}
Similarly, the covariance between two pairs of pulsars, $ab$ and $cd$, is given by
\begin{equation}
    \begin{aligned}
    C_{ab,cd}(\tau) &= \langle (S_{ab}(t,t') - \mu_{ab}(\tau)) (S_{cd}(t,t') - \mu_{cd}(\tau)) \rangle \\
    &= \langle r_a(t) r_b(t') r_c(t) r_d(t') \rangle - \mu_{ab}(\tau) \mu_{cd}(\tau) \\
    &= \mu_{ac}(0) \mu_{bd}(0) + \mu_{ad}(\tau) \mu_{bc}(\tau).
    \end{aligned}
\end{equation}
For a single polarization mode, the variance can be expressed as
\begin{equation}
    (\sigma^A_{ab}(\tau))^2 =  \rho_{aa}^A(0) \rho_{bb}^A(0) + |\rho_{ab}^A(\tau)|^2.
\end{equation}
The autocorrelations $\rho_{aa}^A(0)$ and $\rho_{bb}^A(0)$ in the variance are constant, while the cross-correlation $\rho_{ab}^A(\tau)$ decreases with increasing time lag $\tau$.
Therefore, the variance of the cross-correlation statistic tends to be dominated by the autocorrelation term for large time lag $\tau$.
Fig.~\ref{fig:variance_time_lag} shows the variance for different polarizations as a function of time lag $\tau$.
For any time lag $\tau$, the variance always satisfies the inequality $\sigma^A_{ab}(\tau) \geq \sqrt{\rho_{aa}^A(0) \rho_{bb}^A(0)}$.
The autocorrelation terms therefore provide a lower bound on the variance of the cross-correlation statistic,
and the autocorrelation is usually much stronger than the cross-correlation $\rho_{ab}^A(\tau)$.
Especially for vector and longitudinal modes, the cross-correlation $\rho_{ab}^A(\tau)$ is much weaker than the autocorrelation $\rho_{aa}^A(0)$ and $\rho_{bb}^A(0)$, 
which leads to a relatively large variance of the cross-correlation statistic for vector and longitudinal modes.
In addition, the mean of the cross-correlation statistic decreases with increasing time lag $\tau$,
implying that the signal-to-noise ratio decreases accordingly.

The correlation between pulsar pairs, as it varies with the angular separation, constitutes the characteristic spatial correlation pattern of the SGWB for each polarization mode.
For tensor, vector, and breathing modes, the spatial correlation patterns are determined by the ORFs $\Gamma^A(\gamma_{ab})$.
However, for the longitudinal mode, the spatial correlation pattern is more complicated because of the frequency dependence of the ORF,
and it also depends on the specific shape of the SGWB spectrum $S_h^L(f)$ and on the pulsar distances.
If the distances to the two pulsars are fixed, the spatial correlation pattern for the longitudinal mode can be expressed as
$ \Gamma^L(\gamma_{ab}) = \rho_{ab}^L(\tau)/H^L(\tau) $.
This approach allows us to analyze the spatial correlation pattern for all polarization modes in a unified manner,
with the pattern determined by the ratio of the cross-correlation statistic to the function $H^A(\tau)$.
Except for the longitudinal mode, the spatial correlation pattern is independent of the time lag $\tau$ and is solely determined by the angular separation between the two pulsars.
Moreover, even for a fixed time lag, the spatial correlation pattern of the longitudinal mode still depends on the pulsar distances,
which is significantly different from the other polarization modes.
This difference makes the inter-pulsar correlation pattern of the longitudinal mode more distinct from those of the other polarization modes.

\begin{figure*}   
    \centering
    \includegraphics[width=0.9\textwidth]{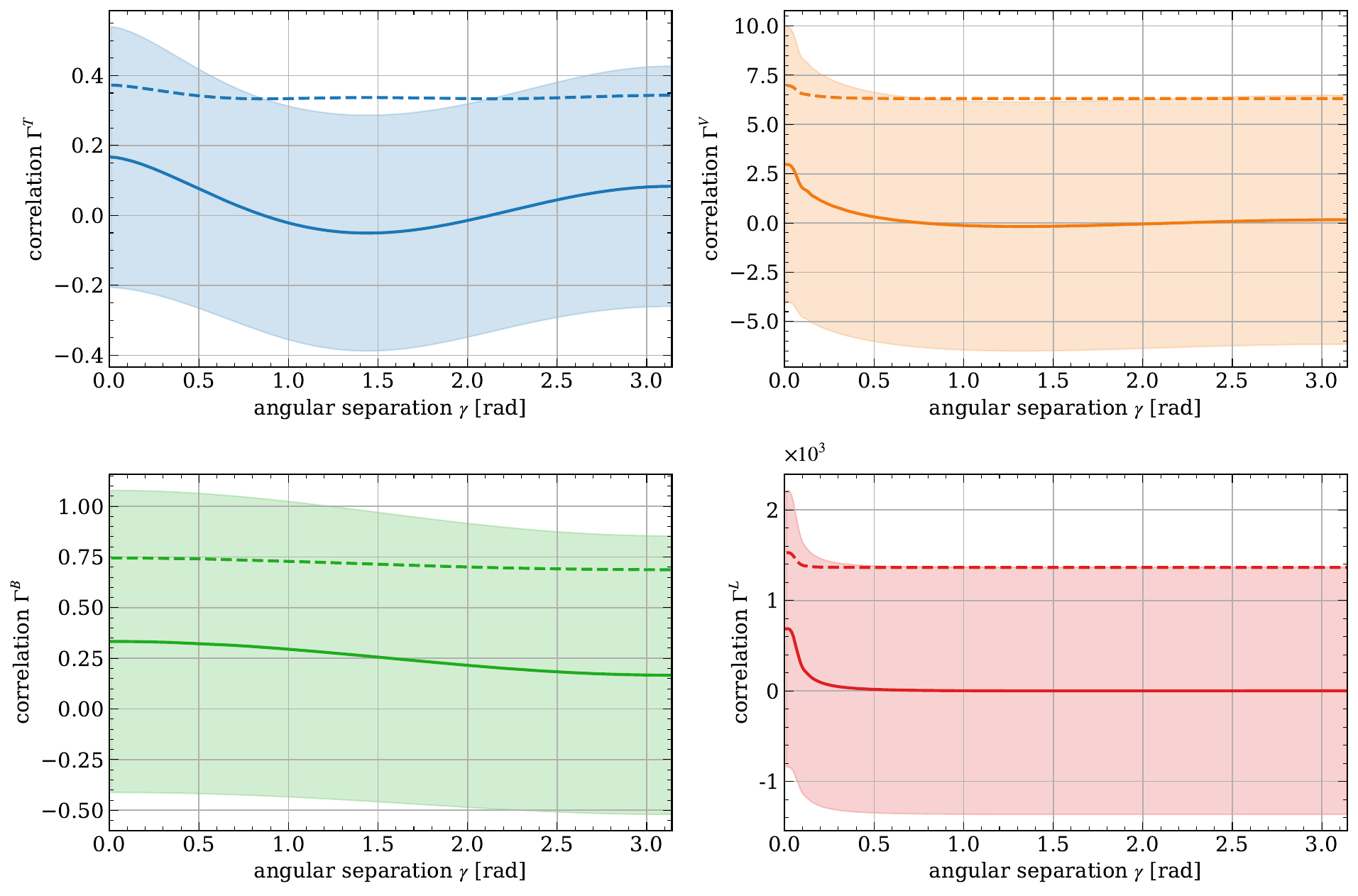}
    \caption{
    The spatial correlation pattern of the SGWB for different polarization modes as a function of the angular separation between pulsars, $\Gamma^A(\gamma_{ab}) = \rho_{ab}^A(0)/H^A(0)$.
    Here, the distances to the two pulsars are set to 1 kpc and 4 kpc, respectively, and the SGWB spectrum is taken to be a power law with index $-2/3$.
    The solid lines in each subfigure represent the spatial correlation pattern for different polarizations at zero time lag, while the dashed lines represent the corresponding variance.
    Among the four polarization modes, the tensor and breathing modes are scaled by factors of 3 and 1.5, respectively, so that their autocorrelations are unity.
    }
    \label{fig:spatial_correlation}
\end{figure*}

Fig.~\ref{fig:spatial_correlation} shows the spatial correlation pattern of the SGWB for different polarization modes as a function of the angular separation between pulsars, $\Gamma^A(\gamma_{ab}) = \rho_{ab}^A(0)/H^A(0)$.
The variance of the spatial correlation pattern for different polarization modes is also shown for comparison.
For any polarization, the standard deviation of the spatial correlation pattern is much greater than the mean,
indicating that a pattern inferred solely from the residual data of two pulsars is dominated by noise.
The distances to the two pulsars are set to 1 kpc and 4 kpc, respectively, and the SGWB spectrum is taken to be a power law with index $-2/3$.
If the distances to the two pulsars are not fixed, as in the real data analysis, the spatial correlation curves for tensor, vector, and breathing modes remain unchanged, 
while the longitudinal curve will change with the distances to the two pulsars.

In general, the SGWB is expected to contain tensor polarizations, with possible contributions from alternative polarizations.
When different polarization modes are mixed, their contributions to the mean of the cross-correlation signal are linearly additive, whereas their contributions to the variance are not.
The timing residuals are linear in the metric perturbations and Gaussian, so the mean of the quadratic correlation statistic is the sum of the contributions from each polarization mode.
The variance, however, involves the fourth moment of the timing residuals and therefore contains cross terms between different polarization modes,
even though the polarization modes themselves are statistically independent.

\section{Mean and Variance of the Correlation Statistic Constructed from Multiple Pulsar Pairs\label{sec4}}
A PTA is composed of multiple pulsars, among which any pair can be used to construct a cross-correlation statistic of the spatial correlation induced by the SGWB.
Except for the longitudinal polarization, the expectation and variance of the statistic for different pulsar pairs depend only on the angular separation between the two pulsars and are independent of the specific pulsars in the pair.
On this basis, a binned average statistic of the spatial correlation can be constructed from multiple pulsar pairs with the same angular separation.
In practical data analysis, all pulsar pairs are usually divided into several bins according to their angular separation,
and the cross-correlation statistic for each bin is obtained by averaging the statistics of all pulsar pairs in that bin to reconstruct the spatial correlation
\cite{2023PRD_HD_var_2}.
The mean of the binned average statistic for a bin with angular separation $\gamma$ is the mean of the statistic for any pulsar pair with that angular separation, which is determined by the ORF at that separation.
The variance of the binned average statistic is more complicated, as it involves the covariance between different pulsar pairs in the same bin.
Binned averaging can reduce the variance associated with individual pair measurements and discrete pulsar sampling,
which is called the pulsar variance \cite{2023PRD_HD_var}.
The covariance between different pulsar pairs, however, produces a non-vanishing variance for the binned average statistic.
In the limit of a large number of pulsar pairs in each bin, the variance of the binned average statistic is significantly reduced compared with that of an individual pulsar pair.
As the number of pulsar pairs in each bin approaches infinity, the variance does not vanish but approaches a finite value called the cosmic variance,
which is caused by the covariance between different pulsar pairs in the same bin.

Given the frequency-domain cross-correlation statistics for a pair of pulsars, $\tilde{S}_{ab}(f)=\tilde{r}_a(f) \tilde{r}_b^*(f)$, the binned average statistic for a bin with angular separation $\gamma$ is constructed by averaging the cross-correlation statistics of all pulsar pairs in that bin:
\begin{equation}
    \tilde{S}_{\gamma}(f) = \frac{1}{N_{\text{bin}}} \sum_{ab}^{\gamma_{ab}=\gamma} \tilde{S}_{ab}(f).
\end{equation}
The mean of the binned average statistic is
\begin{equation}
    \tilde{\mu}_{\gamma}(f) = \frac{1}{N_{\text{bin}}} \sum_{ab}^{\gamma_{ab}=\gamma} \tilde{\mu}_{ab}(f) 
    = \sum_{A} \tilde{H}^{A}(f)\Gamma^A(\gamma).
\end{equation}
The variance of the binned average statistic is
\begin{equation}
    \begin{aligned}
    \tilde{\sigma}^2_{\gamma}(f) &= \langle |\tilde{S}_{\gamma}(f) - \tilde{\mu}_{\gamma}(f) |^2 \rangle \\
    &= \frac{1}{N_{\text{bin}}^2} \sum_{ab}^{\gamma_{ab}=\gamma} \sum_{cd}^{\gamma_{cd}=\gamma} \langle (\tilde{S}_{ab}(f) - \tilde{\mu}_{ab}(f)) (\tilde{S}_{cd}^*(f) - \tilde{\mu}_{cd}^*(f)) \rangle\\
    &= \frac{1}{N_{\text{bin}}^2} \sum_{ab}^{\gamma_{ab}=\gamma} \sum_{cd}^{\gamma_{cd}=\gamma} \tilde{C}_{ab,cd}(f,f)\\
    &= \frac{1}{N_{\text{bin}}^2} \sum_{ab}^{\gamma_{ab}=\gamma} \sum_{cd}^{\gamma_{cd}=\gamma} \tilde{\mu}_{ac}(f) \tilde{\mu}_{bd}^*(f) .
    \end{aligned}
\end{equation}

The variance can be separated into two parts:
\begin{equation}
    \tilde{\sigma}^2_{\gamma}(f)
    =\frac{1}{N_{\text{bin}}^2} \sum_{ab}^{\gamma_{ab}=\gamma}\tilde{\sigma}^2_{ab}(f) + \frac{1}{N_{\text{bin}}^2} \sum_{ab}^{\gamma_{ab}=\gamma} \sum_{cd\neq ab}^{\gamma_{cd}=\gamma} \tilde{\mu}_{ac}(f) \tilde{\mu}_{bd}^*(f).
\end{equation}
If the averaged cross-correlation statistics were independent, the final variance would consist only of the first term.
In this case, the variance of the binned average statistic will be reduced by a factor of $N_{\text{bin}}$ compared to the variance of the cross-correlation statistic for an individual pulsar pair,
and would reduce to zero as the number of pulsar pairs $N_{\text{bin}}$ approaches infinity.
However, the cross-correlation statistics for different pulsar pairs are not independent, because they are all derived from the same realization of the SGWB.
The second term, which is caused by the covariance between different pulsar pairs, does not decrease with increasing number of pulsar pairs,
and will eventually dominate the variance of the binned average statistic.
This term is the contribution to the cosmic variance, which is the lower bound of the variance of the binned average statistic as the number of pulsar pairs in the bin approaches infinity
\cite{2023PRD_HD_var_2}.
The expectation of the covariance between different pulsar pairs in the bin is
\begin{equation}
    \begin{aligned}
    \langle \tilde{\mu}_{ac}(f) \tilde{\mu}_{bd}^*(f) \rangle 
    = \sum_{A,A'} \tilde{H}^{A}(f) \tilde{H}^{A'}(f) 
    \langle \Gamma^A(\gamma_{ac}) \Gamma^{A'}(\gamma_{bd}) \rangle,
    \end{aligned}
\end{equation}
where the four pulsars $a$, $b$, $c$, and $d$ are randomly distributed on the sky with the same angular separation between $a$ and $b$, and between $c$ and $d$: $\gamma_{ab}=\gamma_{cd}=\gamma$.
The expectation of the binned variance can be expressed as
\begin{equation}
    \begin{aligned}
    \langle\tilde{\sigma}^2_{\gamma}(f)\rangle &= \frac{1}{N_{\text{bin}}} \sum_{AA'} \tilde{H}^{A}(f)\tilde{H}^{A'}(f)\Gamma^A_{aa}(f)\Gamma^{A'}_{bb}(f)\\
     &+ \left(1-\frac{1}{N_{\text{bin}}}\right) \sum_{AA'}\tilde{H}^{A}(f) \tilde{H}^{A'}(f)\Sigma_{\text{cos}}^{AA'}(\gamma).
    \end{aligned}
\end{equation}
where $\Sigma_{\text{cos}}^{AA'}(\gamma)$ is the cosmic covariance between polarization modes $A$ and $A'$,
which describes the coupling between different polarization modes:
\begin{equation}
    \Sigma_{\text{cos}}^{AA'}(\gamma) = \langle \Gamma^A(\gamma_{ac}) \Gamma^{A'}(\gamma_{bd}) \rangle |_{\gamma_{ab}=\gamma_{cd}=\gamma}.
\end{equation}
The first term scales as $1/N_{\text{bin}}$ and represents the pulsar variance,
while the second term is independent of $N_{\text{bin}}$ in the large-$N_{\text{bin}}$ limit and represents the cosmic variance.
Its diagonal elements, $\sigma_{\text{cos}}^A(\gamma) = \sqrt{\Sigma_{\text{cos}}^{AA}(\gamma)}$, represent the cosmic variance for a single polarization mode $A$.

For an SGWB with only a single polarization mode, a large number of pulsar pairs in the bin reduces the variance of the binned average statistic,
and the ultimate limit of the variance of the binned average statistic is the cosmic variance for that polarization mode:
\begin{equation}
    \lim_{N_{\text{bin}} \to \infty} \frac{\tilde{\sigma}_{\gamma}(f)}{\tilde{\mu}_{\gamma}(f)} = \frac{\sigma_{\text{cos}}^A(\gamma)}{\Gamma^A(\gamma)}.
\end{equation}
If multiple polarization modes are present simultaneously, their contributions are linearly superimposed in the mean of the binned average statistic, but not in the variance.
Therefore, the limit of the variance will contain contributions from the cosmic covariance between different polarization modes, which is given by
\begin{equation}
    \lim_{N_{\text{bin}} \to \infty} \frac{\tilde{\sigma}_{\gamma}(f)}{\tilde{\mu}_{\gamma}(f)} = \frac{\sqrt{\sum_{AA'}\tilde{H}^{A}(f) \tilde{H}^{A'}(f)\Sigma_{\text{cos}}^{AA'}(\gamma)}}{\sum_A \tilde{H}^{A}(f)\Gamma^A(\gamma)}.
\end{equation}
We will calculate the cosmic variance and covariance for different polarization modes in the next section.

A time-domain binned average statistic can be constructed in a similar way, but its properties are more complicated because both the mean and the variance of the single-pair statistic depend on the time lag.
In this paper, we focus on zero time lag, because the mean correlation is largest while the variance decreases only slowly with $\tau$.
The binned average statistic is then
\begin{equation}
    S_{\gamma}(\tau) = \frac{1}{N_{\text{bin}}} \sum_{ab}^{\gamma_{ab}=\gamma} S_{ab}(t,t-\tau).
\end{equation}
The mean of the binned average statistic is
\begin{equation}
    \mu_{\gamma}(\tau) = \sum_A \Gamma^A(\gamma)H^A(\tau).
\end{equation}
The variance of the binned average statistic is
\begin{equation}\label{eq:variance_binned}
    \begin{aligned}
    \sigma^2_{\gamma}(\tau) &= \langle |S_{\gamma}(t,t') - \mu_{\gamma}(\tau) |^2 \rangle \\
    &= \frac{1}{N_{\text{bin}}^2} \sum_{ab}^{\gamma_{ab}=\gamma} \sum_{cd}^{\gamma_{cd}=\gamma} 
    C_{ab,cd}(\tau)\\
    &= \frac{1}{N_{\text{bin}}^2} \sum_{ab}^{\gamma_{ab}=\gamma} \sum_{cd}^{\gamma_{cd}=\gamma} 
    (\mu_{ac}(0) \mu_{bd}(0) + \mu_{ad}(\tau) \mu_{bc}(\tau) )\\
    \end{aligned}
\end{equation}
Similarly, 
\begin{equation}
    \begin{aligned}
    \langle\sigma^2_{\gamma}(\tau)\rangle &= \frac{1}{N_{\text{bin}}} \sigma^2_{ab}(\tau) + \left(1-\frac{1}{N_{\text{bin}}}\right)\\
    &\times \sum_{AA'}\Sigma_{\text{cos}}^{AA'}(\gamma)
    \left(H^A(0) H^{A'}(0) + H^A(\tau) H^{A'}(\tau)\right).
    \end{aligned}
\end{equation}

\section{Cosmic Variance and Covariance for Different Polarizations\label{sec5}}
The variance of the correlation between pulsar pairs quantifies the uncertainty in measuring the spatial correlation pattern of the SGWB.
For a single pulsar pair, the standard deviation is generally much greater than the mean, so the pattern inferred from the residuals of two pulsars alone is dominated by noise.
Pairs separated by the same angle are expected to have the same mean correlation, but their measured correlations can differ substantially.
Averaging over many pairs with the same angular separation reduces the variance and reveals the pattern more clearly.
However, the pairs are not independent, because they are all induced by the same SGWB.
This covariance between different pairs produces a non-vanishing variance for the binned average statistic that does not decrease with the number of pairs and eventually determines the cosmic-variance limit.

Different polarizations produce distinguishable spatial correlation patterns, which can be used to identify the polarization content of the SGWB.
The randomness of the background, however, causes the measured correlation to deviate from the expected curve for each mode.
Because the cosmic variance sets a lower bound on this deviation, it also sets a fundamental limit on the precision with which the polarization content can be identified.
We now calculate the cosmic variance for the different polarization modes.

The cosmic variance originates from the covariance between pairs with the same angular separation.
It can therefore be obtained by averaging $\Gamma^A(\gamma_{ac})\Gamma^{A}(\gamma_{bd})$ over the sky,
with $\gamma_{ab}=\gamma_{cd}=\gamma$, directly from the definition.
To perform the sky average, we fix the positions of pulsars $a$ and $b$ and randomly distribute pulsars $c$ and $d$ on the sky with the same angular separation $\gamma$.
In this case, the position vectors of pulsars $a$ and $b$ can be chosen as
\begin{equation}
    \hat{p}_a = (0,0,1), \quad \hat{p}_b = (\sin\gamma,0,\cos\gamma),
\end{equation}
and the position vectors of pulsars $c$ and $d$ can be parameterized by an Euler rotation as
\begin{equation}
    \hat{p}_c = R(\phi,\theta,\lambda) \hat{p}_b, \quad \hat{p}_d = R(\phi,\theta,0) \hat{p}_a,
\end{equation}
namely,
\begin{equation}\label{eq:pos_param}
    \begin{aligned}
    \hat{p}_c =& (\cos\phi(\sin\theta\cos\gamma+\cos\theta\cos\lambda\sin\gamma) - \sin\phi\sin\lambda\sin\gamma,\\
    &\sin\phi(\sin\theta\cos\gamma+\cos\theta\cos\lambda\sin\gamma) + \cos\phi\sin\lambda\sin\gamma,\\
    &\cos\theta\cos\gamma-\sin\theta\cos\lambda\sin\gamma), \\
    \hat{p}_d =& (\sin\theta \cos\phi, \sin\theta \sin\phi, \cos\theta).
    \end{aligned}
\end{equation}
The cosmic variance for different polarization modes is obtained by averaging over the sky with this parameterization:
\begin{equation}
    \begin{aligned}
    (\sigma_{\text{cos}}^A(\gamma))^2 &=\frac{1}{8\pi^2} \int_0^{\pi} d\theta\int_0^{2\pi} d\phi\int_0^{2\pi} d\lambda  \\
    &\sin\theta \Gamma^A(\gamma_{ac}) \Gamma^{A}(\gamma_{bd}),
    \end{aligned}
\end{equation}
where 
\begin{equation}
    \begin{aligned}
    &\cos\gamma_{ac} = \hat{p}_a \cdot \hat{p}_c = \cos\theta\cos\gamma-\sin\theta\cos\lambda\sin\gamma,\\
    &\cos\gamma_{bd} = \hat{p}_b \cdot \hat{p}_d = \cos\theta\cos\gamma+\sin\theta\cos\phi\sin\gamma.
    \end{aligned}
\end{equation}
The integrals over $\phi$ and $\lambda$ separate and are identical, so we define
\begin{equation}
    \begin{aligned}
    g^A(\theta,\gamma) &= \frac{1}{2\pi}\int_0^{2\pi} d\lambda \Gamma^A(\gamma_{ac}) 
    = \frac{1}{2\pi}\int_0^{2\pi} d\phi \Gamma^A(\gamma_{bd}).
    \end{aligned}
\end{equation}
The details of the calculation of $g^A(\theta,\gamma)$ for different polarizations are given in Appendix~\ref{appendixA}.
Finally, the cosmic variance for different polarization modes can be expressed as
\begin{equation}\label{eq:cos_var_integral}
    (\sigma_{\text{cos}}^A(\gamma))^2 = \frac{1}{2} \int_0^{\pi} d\theta \sin\theta (g^A(\theta,\gamma))^2.
\end{equation}

Substituting Eqs.~(\ref{eq:gt}), (\ref{eq:gv}), and (\ref{eq:gb}) into the equation above gives the cosmic variance for each polarization as a function of the angular separation $\gamma$:
\begin{equation}
    \begin{aligned}
    (\sigma_{\text{cos}}^T(\gamma))^2 &= \frac{1}{9}\left[-\frac{15}{64}+\frac{49}{192}\cos^2\gamma \right. \\
    &+\frac{3}{16}(\cos\gamma-1)(\cos\gamma+3)\ln\frac{1-\cos\gamma}{2} \\
    &+\frac{3}{16}(\cos\gamma+1)(\cos\gamma-3)\ln\frac{1+\cos\gamma}{2} \\
    &\left.-\frac{3}{8}(3+\cos^2\gamma)\ln\frac{1-\cos\gamma}{2} {} \ln\frac{1+\cos\gamma}{2} \right],
    \end{aligned}
\end{equation}
\begin{equation}
    \begin{aligned}
    (\sigma_{\text{cos}}^V(\gamma))^2 =& \frac{1}{4} - \frac{5}{27}\cos^2\gamma
    -2\ln(\sin\frac{\gamma}{2})\ln(\cos\frac{\gamma}{2}),
    \end{aligned}
\end{equation}
\begin{equation}
    (\sigma_{\text{cos}}^B(\gamma))^2 = \frac{4}{9}\left[\frac{9}{64} + \frac{\cos^2\gamma}{192}\right].
\end{equation}
The cosmic variance obtained for the tensor polarization is consistent with the result in \cite{2023PRD_HD_var},
after accounting for the normalization of the ORF.

The harmonic analysis provides an alternative method for calculating the cosmic variance of different polarization modes
\cite{2015prd_PTA_GWB_nonGR,2017ApJ_Harmonic_PTA_var,2022JCAP_PTA_GWB_var,2023PRD_HD_var}.
The spatial correlation curve $\Gamma^A(\gamma)$ can be expanded in terms of Legendre polynomials $P_l(\cos\gamma)$ as
\begin{equation}
    \Gamma^A(\gamma) = \sum_{l=0}^{\infty} C^A_l \frac{2l+1}{4\pi} P_l(\cos\gamma),
\end{equation}
where the expansion coefficients $C^A_l$ are given by \cite{2015prd_PTA_GWB_nonGR}
\begin{equation}
    \begin{aligned}
    C^T_l &= \frac{2\pi}{(l+2)(l+1)l(l-1)}, & l\geq 2,\\
    C^V_l &= \frac{2\pi}{(l+1)l}(1-\frac{8}{9}\delta_{l1}), & l\geq 1,\\
    C^B_l &= \pi(\delta_{l0}+\frac{1}{9}\delta_{l1}), & l\geq 0.
    \end{aligned}
\end{equation}
The cosmic variances for different polarizations are 
\begin{equation}\label{eq:cos_var_harmonic}
    (\sigma_{\text{cos}}^A(\gamma))^2 = \sum_{l=0}^{\infty} \frac{(C^A_l)^2}{2l+1} (\frac{2l+1}{4\pi})^2 P^2_l(\cos\gamma).
\end{equation}
Numerical evaluation shows that the closed-form cosmic variances agree with the results obtained from the harmonic analysis for all three polarization modes.

If the SGWB contains multiple polarization modes, their cosmic covariance also contributes to the variance.
It follows from replacing the product in Eq.~(\ref{eq:cos_var_integral}) with $g^A g^{A'}$:
\begin{equation}
    \Sigma_{\text{cos}}^{AA'}(\gamma) = \frac{1}{2} \int_0^{\pi} d\theta \sin\theta g^A(\theta,\gamma) g^{A'}(\theta,\gamma).
\end{equation}
Not all of these covariances vanish, the results are
\begin{equation}
    \begin{aligned}
    \Sigma_{\text{cos}}^{TV}(\gamma) &= \frac{1}{3}\left[-\frac{3}{32}+\frac{\cos^2\gamma}{8}+\frac{3}{8}\sin^2\gamma\ln\frac{\sin\gamma}{2}\right.\\
    &\left.+\frac{3}{4}\ln\frac{1-\cos\gamma}{2} {} \ln\frac{1+\cos\gamma}{2} \right],\\
    \end{aligned}
\end{equation}
\begin{equation}
    \Sigma_{\text{cos}}^{TB}(\gamma) = 0,
\end{equation}
\begin{equation}
    \Sigma_{\text{cos}}^{VB}(\gamma) = \frac{\cos^2\gamma}{432}.
\end{equation}
In the harmonic representation, we guess that the cosmic covariance between different polarizations takes the analogous form
\begin{equation}
    \Sigma_{\text{cos}}^{AA'}(\gamma) = \sum_{l=0}^{\infty} \frac{C^A_l C^{A'}_l}{2l+1} (\frac{2l+1}{4\pi})^2 P_l^2(\cos\gamma).
\end{equation}
The simple TB and VB expressions can be verified analytically,
while the TV expression can be checked numerically.
The harmonic representation also makes the vanishing of the TB covariance transparent:
$C^T_l$ starts at $l=2$, whereas $C^B_l$ is nonzero only for $l=0$ and $l=1$, so the two expansions have no overlapping multipoles.

\begin{figure}[t]
    \centering
    \includegraphics[width=0.45\textwidth]{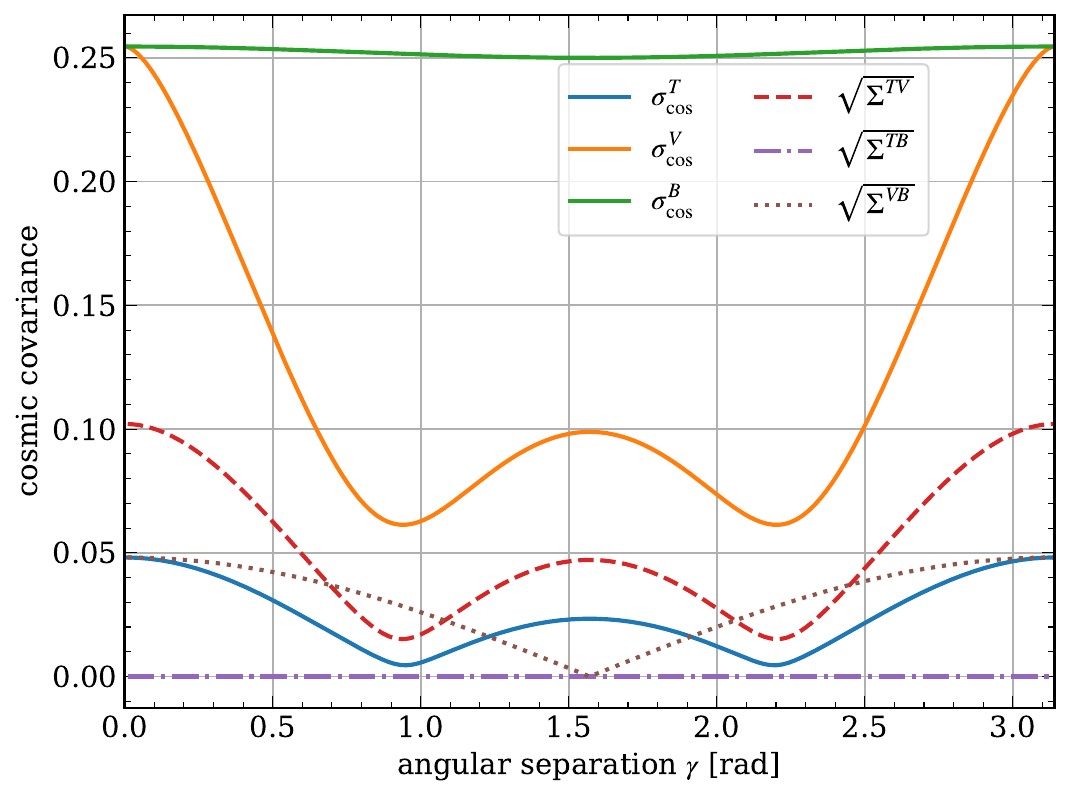}
    \caption{The cosmic variance and covariance between different polarization modes as a function of the angular separation $\gamma$ between a pulsar pair.
    The cosmic variance of each polarization is shown by solid lines, while the cosmic covariance between different polarizations is shown by dashed, dotted, and dash-dotted lines.}
    \label{fig:cosmic_variance}
\end{figure}

Fig.~\ref{fig:cosmic_variance} shows the cosmic variance and covariance between different polarization modes as a function of the angular separation. 
The cosmic variance of the breathing mode is larger than that of the tensor and vector modes.
The cosmic covariance between different polarization modes is generally smaller than the cosmic variances,
but it can still have a non-negligible effect on the polarization resolution of the SGWB with PTAs when multiple polarization modes are mixed.
The cosmic covariance between the tensor and breathing modes is zero, which reduces the difficulty of distinguishing these two polarization modes in PTA observations.

\section{Implications for Polarization Resolution\label{sec6}}
The randomness of the SGWB can cause the cross-correlation of an individual pair of pulsars to deviate significantly from the expected spatial correlation curve.
By averaging the cross-correlation over multiple pulsar pairs with the same angular separation, the variance can be reduced,
but the cosmic variance sets a fundamental limit on the precision with which the spatial correlation pattern can be measured,
and thus limits our ability to identify the polarization content of the SGWB through PTA observations.

The average cross-correlation of a large number of pulsar pairs with the same angular separation $\gamma$ is characterized by the spatial correlation pattern $\Gamma^A(\gamma)$ for each polarization mode $A$.
The variance of the cross-correlation decreases with increasing number of pulsar pairs in the bin.
For a frequency-domain binned average statistic, the fractional uncertainty of the spatial correlation pattern for a large number of pulsar pairs eventually approaches the cosmic variance of a single polarization mode, which is given by
\begin{equation}
    \lim_{N_{\text{bin}}\rightarrow\infty}\frac{\tilde{\sigma}^A_{\gamma}(f)}{\tilde{H}^A(f)} = 
    \sigma_{\text{cos}}^A(\gamma).
\end{equation}
For a large number of pulsar pairs, the variance of the spatial correlation pattern obtained from the frequency-domain statistic is completely characterized by the cosmic variance.
For a time-domain binned average statistic, however, the variance is more complicated because it also depends on the time lag $\tau$.
The fractional uncertainty for a large number of pulsar pairs tends to be
\begin{equation}
    \lim_{N_{\text{bin}}\rightarrow\infty}\frac{\sigma^A_{\gamma}(\tau)}{H^A(\tau)}
    = \sigma_{\text{cos}}^A(\gamma)\sqrt{1+\frac{|H^A(0)|^2}{|H^A(\tau)|^2}}.
\end{equation}
For zero time lag, the fractional uncertainty will be $\sqrt{2}$ times the cosmic variance:
$\sigma^A_{\gamma}(0)\rightarrow\sqrt{2}H^A(0)\sigma_{\text{cos}}^A(\gamma)$.

For mixed polarization modes, the variance of the spatial correlation pattern is more complicated,
because it also depends on the cosmic covariance between different polarization modes.
As the number of pulsar pairs increases, the fractional uncertainty of the frequency-domain binned statistic tends to
\begin{equation}
    \lim_{N_{\text{bin}}\rightarrow\infty}\frac{\tilde{\sigma}_{\gamma}(f)}{\tilde{\mu}_{\gamma}(f)}
    = \frac{\sqrt{\sum_{AA'}\tilde{H}^{A}(f)\tilde{H}^{A'}(f)\Sigma_{\text{cos}}^{AA'}(\gamma)}}
    {\sum_{A}\tilde{H}^{A}(f)\Gamma^{A}(\gamma)},
\end{equation}
while for the time-domain statistic it tends to
\begin{equation}
    \begin{aligned}
    \lim_{N_{\text{bin}}\rightarrow\infty}\frac{\sigma_{\gamma}(\tau)}{\mu_{\gamma}(\tau)}
    &= \Bigg[\sum_{AA'}\Sigma_{\text{cos}}^{AA'}(\gamma)\\
    &\quad \times \big(H^{A}(0)H^{A'}(0)+H^{A}(\tau)H^{A'}(\tau)\big)\Bigg]^{1/2}\\
    &\quad \times \left[\sum_{A}H^{A}(\tau)\Gamma^{A}(\gamma)\right]^{-1}.
    \end{aligned}
\end{equation}
These expressions reduce to the single-mode results when only one diagonal component of $\Sigma_{\text{cos}}^{AA'}$ is nonzero.

We verify these results with numerical simulations.
We simulate the SGWB as a superposition of a large number of randomly distributed point sources of monochromatic gravitational waves,
while simultaneously generating a large number of randomly distributed pulsar pairs with the same angular separation $\gamma$ via Eq.~(\ref{eq:pos_param}).
Subsequently, the frequency-domain and time-domain signals of each pulsar are obtained by linearly superposing the contributions from all point sources.
Finally, the variance of the cross-correlation for any number of pulsar pairs is estimated from repeated simulations and compared with the theoretical predictions.

\begin{figure*}[t]
    \centering
    \includegraphics[width=0.95\textwidth]{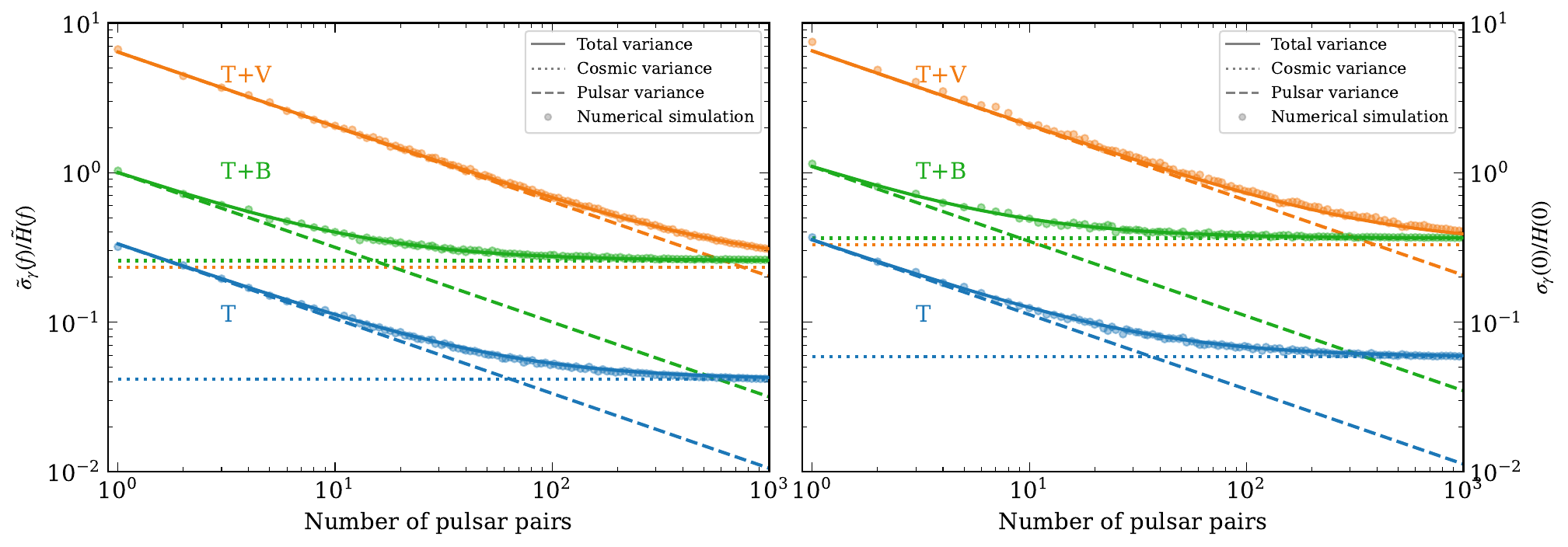}
    \caption{The variance of the cross-correlation as a function of the number of pulsar pairs with angular separation $\gamma=0.3$ for different polarization contents.
    The left and right panels correspond to the frequency-domain and time-domain binned average statistics, respectively,
    and each is normalized by $\tilde{H}^A(f)$ and $H^A(\tau)$ to show the uncertainty of the spatial correlation pattern.
    Each panel includes three cases: the single tensor polarization (blue), the mixed tensor and vector polarizations (orange), and the mixed tensor and breathing polarizations (green). 
    All polarization modes are assumed to share the same power-law spectrum $\tilde{H}(f)$.
    Scattered points represent the variance evaluated from the numerical simulations, while solid lines represent the theoretical predictions.
    The total variance is decomposed into the cosmic variance and pulsar variance,
    represented by dotted and dashed lines, respectively.}
    \label{fig:sigma_N}
\end{figure*}

The variances obtained from the numerical simulations are shown in Fig.~\ref{fig:sigma_N},
where the left and right panels correspond to the frequency-domain and time-domain binned average statistics, respectively.
We consider three cases shown in different colors: single tensor polarization, vector polarization accompanying tensor polarization, and breathing polarization accompanying tensor polarization.
The spectrum of each polarization mode is assumed to be a power law with the same amplitude and spectral index.
For the frequency-domain binned average statistic, the variance of the spatial correlation pattern decreases with increasing number of pulsar pairs and eventually approaches the cosmic variance, which is consistent with our theoretical predictions.
When the number of pulsar pairs is small, the variance is dominated by the pulsar variance $\tilde{\sigma}^2_{ab}/N_{\text{bin}}$.
This part of the variance is determined by the autocorrelation and does not depend on the angular separation $\gamma$.
As the number of pulsar pairs increases, the pulsar variance decreases, and the variance of the spatial correlation pattern is dominated by the cosmic variance $\sigma_{\text{cos}}^A(\gamma)$, which depends on the angular separation $\gamma$.
For the time-domain binned average statistic, the variance shows a similar trend:
it decreases with increasing number of pulsar pairs and eventually approaches a cosmic variance term
that agrees with the theoretical prediction and depends on the time lag.

\begin{figure*}[t]
    \centering
    \includegraphics[width=0.95\textwidth]{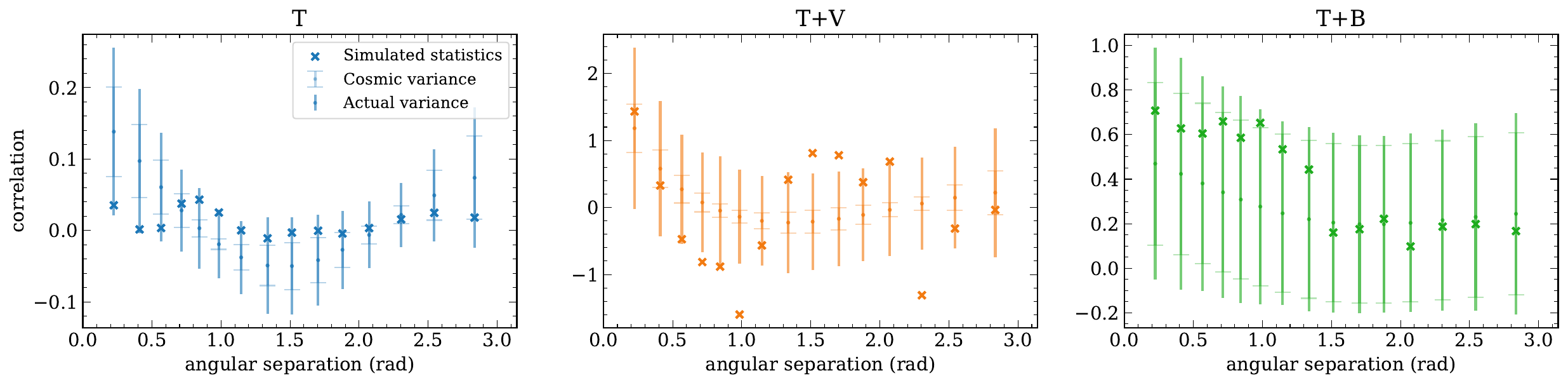}
    \caption{The reconstructed spatial correlation curves for simulated SGWB signals with different polarization content using the pulsar positions of the NANOGrav 15 yr data set.
     The three subplots correspond to the cases of single tensor polarization, vector polarization accompanying tensor polarization, and breathing polarization accompanying tensor polarization, respectively.
     The theoretical variances of the binned average statistic are shown as error bars.}
    \label{fig:orf_simulation_binned}
\end{figure*}

In this sense, for any number of pulsar pairs, the observed correlation can never coincide exactly with the spatial correlation curve.
The cross-correlation observable for individual pulsar pairs is distributed around the spatial correlation curve with a large variance.
Averaging over a large number of pulsar pairs with the same angular separation can reduce the variance of the spatial correlation pattern, but it cannot be reduced to zero because of the cosmic variance.
Therefore, the spatial correlation curve is a statistical concept that describes the expected value of the cross-correlation observable for pulsar pairs with the same angular separation, rather than a deterministic curve that all pulsar pairs must follow.
Differences among polarizations are not merely in the shape of the spatial correlation curve, since the cross-correlation observable is distributed around the spatial correlation curve with nonnegligible variance.
\begin{figure}
    \centering
    \includegraphics[width=0.45\textwidth]{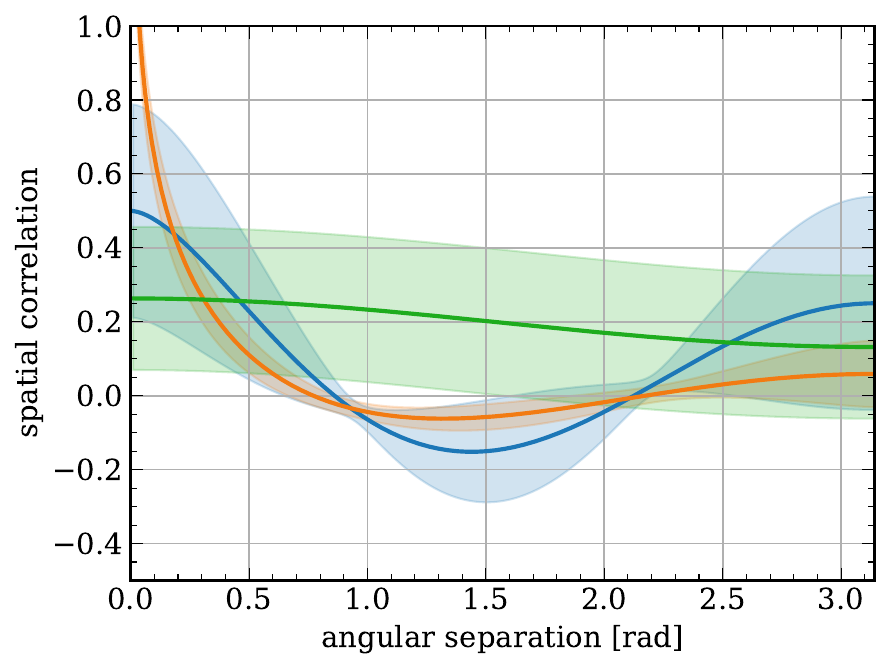}
    \caption{The cosmic variance for different polarization modes as a function of the angular separation $\gamma$.
     The blue, orange, and green lines represent the tensor, vector, and breathing polarizations, respectively.
     The solid lines represent the spatial correlation curve, while the shaded regions represent the cosmic variance around it.}
    \label{fig:cos_var}
\end{figure}

We also perform simulations using the actual pulsar positions of the NANOGrav 15 yr data set \cite{2023ApJL_NG15_GWB} and reconstruct the spatial correlation curve.
Specifically, we divide the angular separation between pulsar pairs into 15 bins, 
with each bin containing approximately 150 pulsar pairs, and calculate the average cross-correlation of pulsar pairs in each bin.
The results are shown in Fig.~\ref{fig:orf_simulation_binned}.
The actual variance of the binned statistic is calculated through Eq.~(\ref{eq:variance_binned}) and is shown as error bars in the figure.
The measured variance is significantly larger than the cosmic variance for the mixed $T+V$ polarization,
because the finite number of pairs leaves a substantial autocorrelation contribution.

Whether different polarizations can be distinguished depends on the extent to which the distributions of the corresponding cross-correlations differ.
This question is central to searches for non-GR correlations in current PTA data.
Fig.~\ref{fig:cos_var} shows the cosmic variance for different polarization modes as a function of the angular separation $\gamma$.
An $L_2$ normalization of the spatial correlation curves is adopted to make their differences more apparent.
The spatial curves of the tensor and vector polarizations generally show a similar trend, except for the pronounced increase of the vector correlation at small angles.
However, the relative cosmic variance of the vector polarization is significantly smaller than that of the tensor polarization, which increases the distinguishability of vector polarization from tensor polarization.
In contrast, the spatial correlation curves of the breathing and vector modes differ more, but the relative cosmic variance of the breathing mode is significantly larger.
By calculating the Bhattacharyya coefficient of the distribution of the cross-correlation observable for different polarizations,
the discriminability of different polarization modes can be quantified.
The Bhattacharyya coefficient is defined as
\begin{equation}
    BC(\gamma) = \int \sqrt{P_1(x|\gamma) P_2(x|\gamma)} dx,
\end{equation}
where $P_1(x|\gamma)$ and $P_2(x|\gamma)$ are the probability density functions of the cross-correlation observable for two polarization modes at angular separation $\gamma$.
The coefficient ranges from 0 to 1: $BC=1$ corresponds to identical distributions, while $BC=0$ corresponds to distributions with disjoint support.
For a Gaussian SGWB, the binned average statistic is also Gaussian-distributed, with a mean proportional to $\Gamma^A(\gamma)$ and variance $\sigma_{\text{cos}}^A(\gamma)$,
so the Bhattacharyya coefficient can be calculated analytically.
Averaging $BC(\gamma)$ over all angular separations yields a single measure of the overall distinguishability of two polarization modes.
The mean coefficients are approximately 0.69 for T-V, 0.73 for T-B, and 0.49 for V-B.
Therefore, even if the data contain only tensor polarization, there is a considerable probability that the signal would be misidentified as breathing or vector polarization.
This result highlights that the cosmic variance, and not only the shape of the mean correlation curve, determines the achievable polarization resolution.

\section{Conclusion\label{sec7}}
The spatial correlation curve, the dependence of the inter-pulsar correlation on the angular separation between the pulsar pair, is the primary observable for identifying the polarization content of the SGWB with PTAs.
Its measurement is limited not only by noise but also by the cosmic variance, which arises because all pulsar pairs sample the same SGWB.

Starting from an isotropic, stationary, unpolarized Gaussian SGWB, we derived the mean and variance of the correlation statistic for a single pulsar pair and for a binned average over multiple pairs.
We showed that the binned variance separates into a pulsar-variance term that decreases as $1/N_{\text{bin}}$ and a cosmic-variance term that remains finite as $N_{\text{bin}}\rightarrow\infty$.
Using a sky-averaging procedure, we obtained closed-form expressions for the cosmic variance of the tensor, vector, and breathing polarizations and for the cosmic covariance between different polarizations,
which is the main new results of this work.
The tensor cosmic variance is consistent with previous calculations \cite{2023PRD_HD_var,2023PRD_HD_var_2}.
The cosmic variance for alternative polarizations obtained from harmonic-space analyses \cite{2015prd_PTA_GWB_nonGR,2022JCAP_PTA_GWB_var} agrees numerically with the closed-form expressions derived here.
Furthermore, the cosmic covariance between different polarizations when they are mixed is evaluated for the first time.

Monte Carlo simulations are used to verify the theoretical predictions for the variance of the cross-correlation statistic.
The variance of the binned average statistic decreases with increasing number of pulsar pairs and eventually approaches the cosmic variance.
The limiting variance for mixed polarization modes contains contributions from the cosmic variance of each mode and from the cosmic covariance between different modes,
as also verified by simulations.
Finally, we used the NANOGrav 15 yr pulsar positions to simulate the cross-correlation statistic and reconstruct the spatial correlation curve,
which shows considerable variance around the theoretical curve, especially for mixtures containing vector polarizations.

The results of this work provide a quantitative measure of the uncertainty in the spatial correlation curve of arbitrary polarizations, 
which is essential for interpreting PTA data and for searches for non-GR polarizations.
The first question is whether a signal containing only tensor polarization could be misidentified as a non-GR polarization.
Any inter-pulsar correlation will be distributed around the mean correlation curve with a variance that is at least the cosmic variance.
Whether the signal will be misidentified depends on how similar the distributions of the cross-correlation statistic are for different polarizations.
The Bhattacharyya coefficients are calculated to quantify the similarity between different polarization modes.
For the three modes considered here, we find $BC\simeq0.69$ for T-V, $0.73$ for T-B, and $0.49$ for V-B.
This means that even if the data contain only tensor polarization, there is a considerable probability that the signal would be misidentified as breathing or vector polarization.
The second question is how large the variance of the measured correlation is for a background with mixed polarizations.
We show that the variance of the measured correlation contains contributions from the cosmic variance of each mode and from the cosmic covariance between different modes.

In this paper, we used simplified statistics as the basis for evaluating the discriminability of each polarization mode.
The cross-correlation statistic between two pulsars $S_{ab}(t,t')$ is constructed from only two individual timing residuals $r_a(t)$ and $r_b(t')$.
In actual PTA data analysis, the residual data of a pulsar constitute a large set of time series.
A frequentist approach called the optimal statistic \cite{2009PRD_PTA_GWB_OS, 2013_ApJ_NG5_GWB_OS, 2015PRD_PTA_GWB_OS} 
is widely used to estimate the amplitude of the SGWB and to search for alternative polarizations, utilizing the complete set of pulsar data.
In fact, the optimal statistic can be expressed as a linear combination of single-pair cross-correlation statistics, namely, $\rho_{ab}=\sum_{i,j}w_{ij}S_{ab}(t_i,t_j)$.
Therefore, the results of this work can be applied to the optimal statistic, allowing assessment of its uncertainty and of the impact of cosmic variance on the polarization resolution of the SGWB.
For the calculation of the variance of the optimal statistic, as well as the impact of cosmic variance on the polarization resolution (including scalar-longitudinal mode), will be left for future work.

\section*{Acknowledgments}
This work is supported by the Natural Science Foundation of China (No. 12405061, No. 12505077) and the National Key R\&D Program of China under Grant No. 2022YFC2204603.

\section*{DATA AVAILABILITY}
The data created for the figures in this study is available from the corresponding author upon reasonable request.

\appendix
\section{Derivation of the cosmic variance for different polarization modes\label{appendixA}}
The cosmic variance for each polarization mode is given by
\begin{equation}
    \begin{aligned}
    (\sigma_{\text{cos}}^A(\gamma))^2 &=\frac{1}{8\pi^2} \int_0^{\pi} d\theta\int_0^{2\pi} d\phi\int_0^{2\pi} d\lambda  
    \sin\theta \Gamma^A(\gamma_{ac}) \Gamma^{A}(\gamma_{bd}),
    \end{aligned}
\end{equation}
where
\begin{equation}
    \begin{aligned}
    &\cos\gamma_{ac} = \cos\theta\cos\gamma-\sin\theta\cos\lambda\sin\gamma,\\
    &\cos\gamma_{bd} = \cos\theta\cos\gamma+\sin\theta\cos\phi\sin\gamma.
    \end{aligned}
\end{equation}
The integrals over $\phi$ and $\lambda$ separate and are identical, so we define
\begin{equation}
    \begin{aligned}
    g^A(\theta,\gamma) &= \frac{1}{2\pi}\int_0^{2\pi} d\lambda \Gamma^A(\gamma_{ac}) 
    = \frac{1}{2\pi}\int_0^{2\pi} d\phi \Gamma^A(\gamma_{bd}).
    \end{aligned}
\end{equation}

First, for the tensor mode, we have
\begin{equation}
    \begin{aligned}
    g^T(\theta,\gamma) =& \frac{1}{2\pi}\int_0^{2\pi} d\lambda (\frac{1}{8} + \frac{\cos\theta\cos\gamma+\sin\theta\cos\lambda\sin\gamma}{24} \\
    &+\frac{a-b\cos\lambda}{4} \ln \frac{a-b\cos\lambda}{2}),
    \end{aligned}
\end{equation}
where $a = 1-\cos\theta\cos\gamma$ and $b = \sin\theta\sin\gamma$.
Defining
\begin{equation}
    I(a) = \int_0^{2\pi} d\lambda\, (a-b\cos\lambda) \ln \frac{a-b\cos\lambda}{2},
\end{equation}
the derivative of $I(a)$ with respect to $a$ is
\begin{equation}
    \begin{aligned}
    I'(a) &= \int_0^{2\pi} d\lambda(1 + \ln \frac{a-b\cos\lambda}{2} )\\
    &= 2\pi (1+\ln \frac{a+\sqrt{a^2-b^2}}{4}).
    \end{aligned}
\end{equation}
Therefore, we have
\begin{equation}
    I(a) = 2\pi (a\ln \frac{a+\sqrt{a^2-b^2}}{4}+a-\sqrt{a^2-b^2}).
\end{equation}
\begin{widetext}
Finally, the function $g^T(\theta,\gamma)$ can be expressed as
\begin{equation}\label{eq:gt}
    \begin{aligned}
    g^T(\theta,\gamma) =& \frac{1}{8} + \frac{\cos\theta\cos\gamma}{24} + \frac{1}{8\pi}I(a)\\
    =& \frac{1}{8} + \frac{\cos\theta\cos\gamma}{24} + \frac{1}{4}
    \left[(1-\cos\theta\cos\gamma)\ln\frac{1-\cos\theta\cos\gamma+|\cos\theta-\cos\gamma|}{4} 
    + 1-\cos\theta\cos\gamma - |\cos\theta-\cos\gamma| \right] \\
    =& \begin{cases}
    \dfrac{1}{8} + \dfrac{\cos\theta\cos\gamma}{24} + \dfrac{1}{4}
    \left[(1-\cos\theta\cos\gamma)\ln\dfrac{(1+\cos\theta)(1-\cos\gamma)}{4}
    + (1-\cos\theta)(1+\cos\gamma) \right], & \theta < \gamma,\\
    \dfrac{1}{8} + \dfrac{\cos\theta\cos\gamma}{24} + \dfrac{1}{4}
    \left[(1-\cos\theta\cos\gamma)\ln\dfrac{(1-\cos\theta)(1+\cos\gamma)}{4}
    + (1+\cos\theta)(1-\cos\gamma) \right], & \theta > \gamma.
    \end{cases}
    \end{aligned}
\end{equation}
For the vector mode, we have
\begin{equation}\label{eq:gv}
    \begin{aligned}
    g^V(\theta,\gamma) =& \frac{1}{2\pi}\int_0^{2\pi} d\lambda (-\frac{1}{2} - \frac{2\cos\theta\cos\gamma+2\sin\theta\cos\lambda\sin\gamma}{3} 
    - \frac{1}{2}\ln \frac{1-\cos\theta\cos\gamma-\sin\theta\cos\lambda\sin\gamma}{2})\\
    =& -\frac{1}{2} - \frac{2\cos\theta\cos\gamma}{3} - \frac{1}{2}
    \ln \frac{1-\cos\theta\cos\gamma+|\cos\theta-\cos\gamma|}{4}.
    \end{aligned}
\end{equation}
For the breathing mode, we have
\begin{equation}\label{eq:gb}
    \begin{aligned}
    g^B(\theta,\gamma) =& \frac{1}{2\pi}\int_0^{2\pi} d\lambda (\frac{1}{4} + \frac{\cos\theta\cos\gamma+\sin\theta\cos\lambda\sin\gamma}{12})\\
    =& \frac{1}{4} + \frac{\cos\theta\cos\gamma}{12}.
    \end{aligned}
\end{equation}
Substituting these expressions into Eq.~(\ref{eq:cos_var_integral}) yields the closed-form cosmic variances presented in Sec.~\ref{sec5}.
\end{widetext}

\bibliography{reference}

\end{document}